\documentclass[aps,prd,10pt,twocolumn,superscriptaddress,nofootinbib,floatfix]{revtex4-2}

\usepackage{amsmath,amssymb}
\usepackage{graphicx}
\usepackage{bm}
\usepackage{booktabs}
\usepackage{pgfplots}
\pgfplotsset{compat=1.16}
\usepackage[utf8]{inputenc}
\usepackage[T1]{fontenc}
\usepackage[colorlinks=true,linkcolor=blue,citecolor=blue,urlcolor=blue]{hyperref}
\hypersetup{pdftitle={Lepton-Flavor Asymmetries and the Sterile-Neutrino Decay Line},pdfauthor={A. Ghaffary}}

\newcommand{\ms}{m_s}
\newcommand{\sinsq}{\sin^2 2\theta}
\newcommand{\Tnu}{T_{\nu,0}}
\newcommand{\qrms}{q_{\rm rms}}
\newcommand{\Ezero}{E_0}
\newcommand{\sigp}{\sigma_{\rm p}}
\newcommand{\sigh}{\sigma_{\rm h}}
\newcommand{\sigi}{\sigma_{\rm inst}}
\newcommand{\sigtot}{\sigma_{\rm tot}}
\newcommand{\Nsig}{N_{\rm sig}}
\newcommand{\mwdm}{m_{\rm WDM}}
\newcommand{\ave}[1]{\left\langle #1\right\rangle}
\newcommand{\eV}{\,\mathrm{eV}}
\newcommand{\keV}{\,\mathrm{keV}}
\newcommand{\meV}{\,\mathrm{meV}}

\begin{document}

\title{Spectral Information in the Sterile-Neutrino Decay Line}

\author{A.\! Ghaffary}
\email{abozar.gh@gmail.com}
\affiliation{Department of Physics, Yazd University, Yazd, Iran}

\date{\today}

\begin{abstract}
Resonant production of keV sterile-neutrino dark matter with large lepton-flavor
asymmetries and nearly vanishing total lepton number can generate non-thermal momentum
distributions that depend on the flavor pattern. We examine whether the line from
$\nu_s\to\nu_a\gamma$ retains this information. For unclustered parents, the even part
of the non-relativistic intrinsic profile is in one-to-one correspondence with the
momentum distribution $f_s(q)$, even if the decay is anisotropic in the rest frame; the
odd part, absent for Majorana parents, measures the product of $f_s(q)$ and the angular
analyzing power. The variance about the rest-frame energy depends only on the rms
comoving momentum, $\sigma_{\rm p}=T_{\nu,0}q_{\rm rms}/(2\sqrt3)$, independent of
$m_s$. This width is far below halo and detector broadening. Under idealized Gaussian,
background-free assumptions, resolving a factor-of-two difference in $q_{\rm rms}$
requires more than $10^{16}$ signal photons, and distinguishing equal-width
illustrative profiles by their kurtosis requires $10^{34}$--$10^{35}$. These estimates
are optimistic lower bounds; realistic backgrounds and uncertainties in the line-spread
function further degrade sensitivity. In bound halos the primordial distribution acts
through the phase-space density rather than as an additive Doppler width. The practical
handle on the flavor pattern is therefore the structure-formation transfer function
computed from the full production spectrum.
\end{abstract}

\maketitle

% ==============================================================================
\section{Introduction}
\label{sec:intro}
% ==============================================================================

A sterile neutrino $\nu_s$ with a mass in the keV range is a well-motivated
dark-matter (DM) candidate~\cite{DodelsonWidrow1994,AsakaShaposhnikov2005,Boyarsky2019}.
It decays radiatively, $\nu_s\to\nu_a+\gamma$, producing a narrow X-ray line at
$E\simeq\ms/2$ that is the primary indirect signature of the scenario; the
unidentified $3.5$\,keV feature~\cite{Bulbul2014,Boyarsky2014} was a prominent
example of such a search. Its dark-matter interpretation remains under debate:
blank-sky analyses have placed strong constraints~\cite{Dessert2020}, while
counter-arguments have also been presented~\cite{Boyarsky2020}. In the non-resonant Dodelson--Widrow mechanism the
mixing angle required to obtain the observed abundance is in conflict with X-ray
and structure-formation bounds~\cite{Boyarsky2019}. Resonant production in the
presence of a lepton asymmetry~\cite{ShiFuller1999,Abazajian2001,Laine2008,Ghiglieri2015,Venumadhav2016}
lowers the required mixing and is therefore the standard way to reopen the
parameter space.

Akita, Hamaguchi and Ovchynnikov~\cite{Akita2026} recently studied the resonant
mechanism in the presence of large lepton-\emph{flavor} asymmetries
$L_\alpha$ ($\alpha=e,\mu,\tau$) with an almost vanishing total
$L=\sum_\alpha L_\alpha$. Such asymmetries are only weakly constrained by
BBN and CMB data, because flavor oscillations redistribute them before nucleosynthesis~\cite{Dolgov2002,Domcke2025}, yet
they can drive resonant conversion at earlier times. Using semiclassical kinetic equations with non-averaged oscillations, they
delineate the maximal $(\ms,\sinsq)$ region and find that increasing the flavor
asymmetry tends to produce a warmer spectrum~\cite{Akita2026}. A closely related
study of the saturation of resonant production at large asymmetries appeared
in Ref.~\cite{Gorbunov2026}, which also reports examples with similar mean momenta but considerably different spectral shapes.

Different flavor patterns thus yield different non-thermal momentum distributions
$f_s(q)$, and one may ask whether the decay line retains a memory of them. The
answer requires a distinction between the \emph{intrinsic} profile, which in an
idealized setting encodes $f_s(q)$ completely, and the \emph{observed} profile, in
which that information is overwhelmed by gravitational motion and detector response.
The relevant momentum is the present-day one, redshifted since production, with
typical velocities $10^{-8}$--$10^{-7}\,c$. The analysis is purely kinematic and
model-independent; it does not rely on any particular solution of the production
equations. Our results are:
Our results are as follows: the general intrinsic profile for an arbitrary
spectrum, its inversion formula, and its moments (Sec.~\ref{sec:kin}); the
conditions of validity regarding spin, helicity-dependent emission, and
gravitational clustering (Sec.~\ref{sec:validity}); a comparison with halo and
instrumental broadening (Sec.~\ref{sec:budget}) together with idealized
photon-number requirements for both width and shape
(Sec.~\ref{sec:detect}); and the approximate relation between $\qrms$ and the
thermal-relic-equivalent mass (Sec.~\ref{sec:where}).
We do not solve the kinetic equations. The spectra of specific flavor patterns must
be taken from calculations such as Ref.~\cite{Akita2026}; the shapes used below as
examples are purely illustrative and are not predictions of any flavor model. The
kinematic results themselves---the inversion formula, the width formula, and the
photon-number estimates---are model-independent and apply to any $f_s(q)$.

% ==============================================================================
\section{Kinematics of the decay line}
\label{sec:kin}
% ==============================================================================

\subsection{Decay in flight}

In the rest frame of the parent the photon energy is
\begin{equation}
\Ezero=\frac{\ms^2-m_a^2}{2\ms}\simeq\frac{\ms}{2},
\label{eq:E0}
\end{equation}
where the active-neutrino mass $m_a$ is neglected: cosmological bounds~\cite{Planck2018} imply $m_a\lesssim0.1$\,eV, and even the laboratory bound $m_a<0.45$\,eV~\cite{KATRIN2025} shifts $\Ezero$ by less than $2\times10^{-5}$\,eV. The two-body radiative-decay kinematics and its use for distinguishing Dirac and Majorana cases are discussed in Refs.~\cite{PalWolfenstein1982,Balantekin2019}. Let $\theta^\ast$ be the rest-frame angle
between the photon and the boost direction. If $\cos\theta^\ast$ is uniform on
$[-1,1]$ (see Sec.~\ref{sec:validity} for the conditions), a parent with velocity
$\beta$ and Lorentz factor $\gamma$ produces
\begin{equation}
E=\gamma\,\Ezero\,(1+\beta\cos\theta^\ast),
\label{eq:Elab}
\end{equation}
so that
\begin{equation}
P(E\,|\,\beta)=\frac{1}{2\gamma\beta\Ezero}\,,\qquad
|E-\gamma\Ezero|\le\gamma\beta\Ezero,
\label{eq:box}
\end{equation}
a box with mean $\gamma\Ezero$ and variance $(\gamma\beta\Ezero)^2/3$. The box
describes parents of a \emph{single} speed. For a population with isotropically
distributed momenta, the spectrum seen by a distant observer equals the
direction-integrated spectrum.

\subsection{General profile and its inversion}
\label{sec:redshift}

The physical momentum today is $k=q\,\Tnu$, with $\Tnu=1.68\times10^{-4}$\,eV, corresponding to the standard relic-neutrino temperature after electron--positron annihilation~\cite{Mangano2005}. Here
$q$ is defined with respect to the \emph{present} neutrino temperature. Kinetic
codes often quote $y=k/T$ at a production temperature $T_{\rm p}$; entropy
conservation gives $q\simeq y\,[10.75/g_{\ast s}(T_{\rm p})]^{1/3}$, a factor of
about $0.86$ for $g_{\ast s}\simeq17$~\cite{Saikawa2018}. This conversion follows from entropy conservation in the coupled plasma and the subsequent redshifting of decoupled momenta~\cite{Mangano2005}. After production has ended, the collisionless distribution is conserved as a function of comoving momentum.

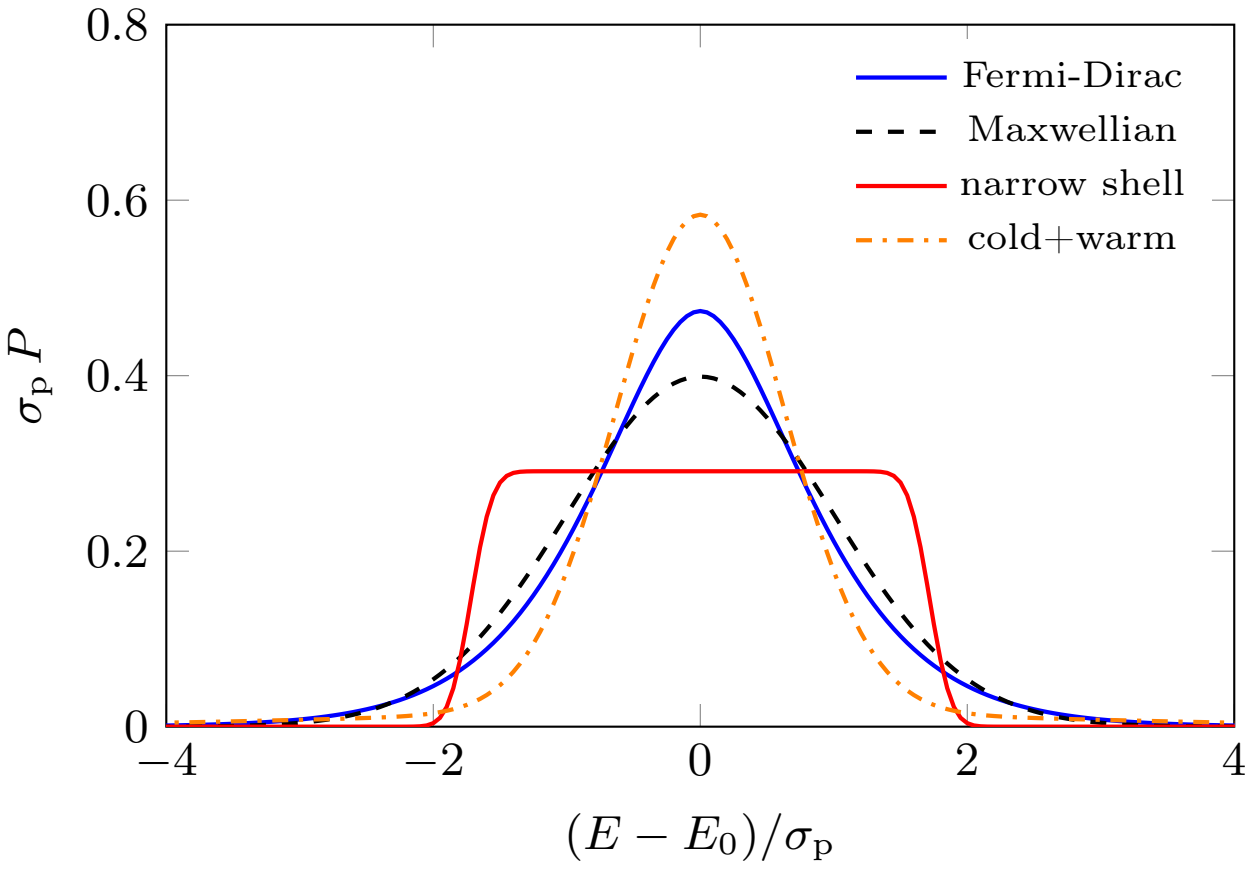
\begin{figure}[!htbp]
\centering
\begin{tikzpicture}
\begin{axis}[width=\columnwidth,height=0.72\columnwidth,
xlabel={$(E-E_0)/\sigp$},ylabel={$\sigp\,P$},xmin=-4,xmax=4,ymin=0,ymax=0.8,
legend style={font=\scriptsize,draw=none,at={(0.98,0.98)},anchor=north east}]
\addplot[blue,thick,mark=none] coordinates {(-6.00,0.00003)(-5.95,0.00003)(-5.90,0.00004)(-5.85,0.00004)(-5.80,0.00004)(-5.75,0.00005)(-5.70,0.00005)(-5.65,0.00006)(-5.60,0.00006)(-5.55,0.00007)(-5.50,0.00008)(-5.45,0.00009)(-5.40,0.00009)(-5.35,0.00010)(-5.30,0.00011)(-5.25,0.00013)(-5.20,0.00014)(-5.15,0.00015)(-5.10,0.00017)(-5.05,0.00018)(-5.00,0.00020)(-4.95,0.00022)(-4.90,0.00024)(-4.85,0.00027)(-4.80,0.00030)(-4.75,0.00033)(-4.70,0.00036)(-4.65,0.00039)(-4.60,0.00043)(-4.55,0.00047)(-4.50,0.00052)(-4.45,0.00057)(-4.40,0.00063)(-4.35,0.00069)(-4.30,0.00076)(-4.25,0.00083)(-4.20,0.00091)(-4.15,0.00100)(-4.10,0.00110)(-4.05,0.00121)(-4.00,0.00132)(-3.95,0.00145)(-3.90,0.00159)(-3.85,0.00175)(-3.80,0.00191)(-3.75,0.00210)(-3.70,0.00230)(-3.65,0.00252)(-3.60,0.00276)(-3.55,0.00303)(-3.50,0.00332)(-3.45,0.00363)(-3.40,0.00398)(-3.35,0.00436)(-3.30,0.00477)(-3.25,0.00522)(-3.20,0.00572)(-3.15,0.00626)(-3.10,0.00685)(-3.05,0.00749)(-3.00,0.00819)(-2.95,0.00895)(-2.90,0.00979)(-2.85,0.01070)(-2.80,0.01169)(-2.75,0.01277)(-2.70,0.01394)(-2.65,0.01522)(-2.60,0.01662)(-2.55,0.01813)(-2.50,0.01978)(-2.45,0.02157)(-2.40,0.02351)(-2.35,0.02563)(-2.30,0.02792)(-2.25,0.03040)(-2.20,0.03310)(-2.15,0.03602)(-2.10,0.03918)(-2.05,0.04260)(-2.00,0.04629)(-1.95,0.05029)(-1.90,0.05459)(-1.85,0.05925)(-1.80,0.06425)(-1.75,0.06964)(-1.70,0.07544)(-1.65,0.08167)(-1.60,0.08835)(-1.55,0.09550)(-1.50,0.10316)(-1.45,0.11134)(-1.40,0.12006)(-1.35,0.12936)(-1.30,0.13923)(-1.25,0.14969)(-1.20,0.16078)(-1.15,0.17247)(-1.10,0.18479)(-1.05,0.19772)(-1.00,0.21125)(-0.95,0.22538)(-0.90,0.24005)(-0.85,0.25524)(-0.80,0.27088)(-0.75,0.28693)(-0.70,0.30327)(-0.65,0.31982)(-0.60,0.33647)(-0.55,0.35306)(-0.50,0.36947)(-0.45,0.38548)(-0.40,0.40091)(-0.35,0.41556)(-0.30,0.42916)(-0.25,0.44148)(-0.20,0.45223)(-0.15,0.46113)(-0.10,0.46788)(-0.05,0.47216)(0.00,0.47366)(0.05,0.47216)(0.10,0.46788)(0.15,0.46113)(0.20,0.45223)(0.25,0.44148)(0.30,0.42916)(0.35,0.41556)(0.40,0.40091)(0.45,0.38548)(0.50,0.36947)(0.55,0.35306)(0.60,0.33647)(0.65,0.31982)(0.70,0.30327)(0.75,0.28693)(0.80,0.27088)(0.85,0.25524)(0.90,0.24005)(0.95,0.22538)(1.00,0.21125)(1.05,0.19772)(1.10,0.18479)(1.15,0.17247)(1.20,0.16078)(1.25,0.14969)(1.30,0.13923)(1.35,0.12936)(1.40,0.12006)(1.45,0.11134)(1.50,0.10316)(1.55,0.09550)(1.60,0.08835)(1.65,0.08167)(1.70,0.07544)(1.75,0.06964)(1.80,0.06425)(1.85,0.05925)(1.90,0.05459)(1.95,0.05029)(2.00,0.04629)(2.05,0.04260)(2.10,0.03918)(2.15,0.03602)(2.20,0.03310)(2.25,0.03040)(2.30,0.02792)(2.35,0.02563)(2.40,0.02351)(2.45,0.02157)(2.50,0.01978)(2.55,0.01813)(2.60,0.01662)(2.65,0.01522)(2.70,0.01394)(2.75,0.01277)(2.80,0.01169)(2.85,0.01070)(2.90,0.00979)(2.95,0.00895)(3.00,0.00819)(3.05,0.00749)(3.10,0.00685)(3.15,0.00626)(3.20,0.00572)(3.25,0.00522)(3.30,0.00477)(3.35,0.00436)(3.40,0.00398)(3.45,0.00363)(3.50,0.00332)(3.55,0.00303)(3.60,0.00276)(3.65,0.00252)(3.70,0.00230)(3.75,0.00210)(3.80,0.00191)(3.85,0.00175)(3.90,0.00159)(3.95,0.00145)(4.00,0.00132)(4.05,0.00121)(4.10,0.00110)(4.15,0.00100)(4.20,0.00091)(4.25,0.00083)(4.30,0.00076)(4.35,0.00069)(4.40,0.00063)(4.45,0.00057)(4.50,0.00052)(4.55,0.00047)(4.60,0.00043)(4.65,0.00039)(4.70,0.00036)(4.75,0.00033)(4.80,0.00030)(4.85,0.00027)(4.90,0.00024)(4.95,0.00022)(5.00,0.00020)(5.05,0.00018)(5.10,0.00017)(5.15,0.00015)(5.20,0.00014)(5.25,0.00013)(5.30,0.00011)(5.35,0.00010)(5.40,0.00009)(5.45,0.00009)(5.50,0.00008)(5.55,0.00007)(5.60,0.00006)(5.65,0.00006)(5.70,0.00005)(5.75,0.00005)(5.80,0.00004)(5.85,0.00004)(5.90,0.00004)(5.95,0.00003)(6.00,0.00003)};
\addlegendentry{Fermi-Dirac}
\addplot[black,dashed,thick,mark=none] coordinates {(-6.00,0.00000)(-5.95,0.00000)(-5.90,0.00000)(-5.85,0.00000)(-5.80,0.00000)(-5.75,0.00000)(-5.70,0.00000)(-5.65,0.00000)(-5.60,0.00000)(-5.55,0.00000)(-5.50,0.00000)(-5.45,0.00000)(-5.40,0.00000)(-5.35,0.00000)(-5.30,0.00000)(-5.25,0.00000)(-5.20,0.00000)(-5.15,0.00000)(-5.10,0.00000)(-5.05,0.00000)(-5.00,0.00000)(-4.95,0.00000)(-4.90,0.00000)(-4.85,0.00000)(-4.80,0.00000)(-4.75,0.00001)(-4.70,0.00001)(-4.65,0.00001)(-4.60,0.00001)(-4.55,0.00001)(-4.50,0.00002)(-4.45,0.00002)(-4.40,0.00002)(-4.35,0.00003)(-4.30,0.00004)(-4.25,0.00005)(-4.20,0.00006)(-4.15,0.00007)(-4.10,0.00009)(-4.05,0.00011)(-4.00,0.00013)(-3.95,0.00016)(-3.90,0.00020)(-3.85,0.00024)(-3.80,0.00029)(-3.75,0.00035)(-3.70,0.00042)(-3.65,0.00051)(-3.60,0.00061)(-3.55,0.00073)(-3.50,0.00087)(-3.45,0.00104)(-3.40,0.00123)(-3.35,0.00146)(-3.30,0.00172)(-3.25,0.00203)(-3.20,0.00238)(-3.15,0.00279)(-3.10,0.00327)(-3.05,0.00381)(-3.00,0.00443)(-2.95,0.00514)(-2.90,0.00595)(-2.85,0.00687)(-2.80,0.00792)(-2.75,0.00909)(-2.70,0.01042)(-2.65,0.01191)(-2.60,0.01358)(-2.55,0.01545)(-2.50,0.01753)(-2.45,0.01984)(-2.40,0.02240)(-2.35,0.02522)(-2.30,0.02833)(-2.25,0.03174)(-2.20,0.03548)(-2.15,0.03955)(-2.10,0.04399)(-2.05,0.04880)(-2.00,0.05400)(-1.95,0.05960)(-1.90,0.06562)(-1.85,0.07207)(-1.80,0.07896)(-1.75,0.08628)(-1.70,0.09406)(-1.65,0.10227)(-1.60,0.11093)(-1.55,0.12002)(-1.50,0.12953)(-1.45,0.13944)(-1.40,0.14974)(-1.35,0.16039)(-1.30,0.17138)(-1.25,0.18266)(-1.20,0.19420)(-1.15,0.20595)(-1.10,0.21786)(-1.05,0.22989)(-1.00,0.24198)(-0.95,0.25407)(-0.90,0.26609)(-0.85,0.27799)(-0.80,0.28970)(-0.75,0.30115)(-0.70,0.31226)(-0.65,0.32298)(-0.60,0.33323)(-0.55,0.34295)(-0.50,0.35207)(-0.45,0.36053)(-0.40,0.36828)(-0.35,0.37525)(-0.30,0.38139)(-0.25,0.38667)(-0.20,0.39105)(-0.15,0.39448)(-0.10,0.39695)(-0.05,0.39844)(0.00,0.39894)(0.05,0.39844)(0.10,0.39695)(0.15,0.39448)(0.20,0.39105)(0.25,0.38667)(0.30,0.38139)(0.35,0.37525)(0.40,0.36828)(0.45,0.36053)(0.50,0.35207)(0.55,0.34295)(0.60,0.33323)(0.65,0.32298)(0.70,0.31226)(0.75,0.30115)(0.80,0.28970)(0.85,0.27799)(0.90,0.26609)(0.95,0.25407)(1.00,0.24198)(1.05,0.22989)(1.10,0.21786)(1.15,0.20595)(1.20,0.19420)(1.25,0.18266)(1.30,0.17138)(1.35,0.16039)(1.40,0.14974)(1.45,0.13944)(1.50,0.12953)(1.55,0.12002)(1.60,0.11093)(1.65,0.10227)(1.70,0.09406)(1.75,0.08628)(1.80,0.07896)(1.85,0.07207)(1.90,0.06562)(1.95,0.05960)(2.00,0.05400)(2.05,0.04880)(2.10,0.04399)(2.15,0.03955)(2.20,0.03548)(2.25,0.03174)(2.30,0.02833)(2.35,0.02522)(2.40,0.02240)(2.45,0.01984)(2.50,0.01753)(2.55,0.01545)(2.60,0.01358)(2.65,0.01191)(2.70,0.01042)(2.75,0.00909)(2.80,0.00792)(2.85,0.00687)(2.90,0.00595)(2.95,0.00514)(3.00,0.00443)(3.05,0.00381)(3.10,0.00327)(3.15,0.00279)(3.20,0.00238)(3.25,0.00203)(3.30,0.00172)(3.35,0.00146)(3.40,0.00123)(3.45,0.00104)(3.50,0.00087)(3.55,0.00073)(3.60,0.00061)(3.65,0.00051)(3.70,0.00042)(3.75,0.00035)(3.80,0.00029)(3.85,0.00024)(3.90,0.00020)(3.95,0.00016)(4.00,0.00013)(4.05,0.00011)(4.10,0.00009)(4.15,0.00007)(4.20,0.00006)(4.25,0.00005)(4.30,0.00004)(4.35,0.00003)(4.40,0.00002)(4.45,0.00002)(4.50,0.00002)(4.55,0.00001)(4.60,0.00001)(4.65,0.00001)(4.70,0.00001)(4.75,0.00001)(4.80,0.00000)(4.85,0.00000)(4.90,0.00000)(4.95,0.00000)(5.00,0.00000)(5.05,0.00000)(5.10,0.00000)(5.15,0.00000)(5.20,0.00000)(5.25,0.00000)(5.30,0.00000)(5.35,0.00000)(5.40,0.00000)(5.45,0.00000)(5.50,0.00000)(5.55,0.00000)(5.60,0.00000)(5.65,0.00000)(5.70,0.00000)(5.75,0.00000)(5.80,0.00000)(5.85,0.00000)(5.90,0.00000)(5.95,0.00000)(6.00,0.00000)};
\addlegendentry{Maxwellian}
\addplot[red,thick,mark=none] coordinates {(-6.00,0.00000)(-5.95,0.00000)(-5.90,0.00000)(-5.85,0.00000)(-5.80,0.00000)(-5.75,0.00000)(-5.70,0.00000)(-5.65,0.00000)(-5.60,0.00000)(-5.55,0.00000)(-5.50,0.00000)(-5.45,0.00000)(-5.40,0.00000)(-5.35,0.00000)(-5.30,0.00000)(-5.25,0.00000)(-5.20,0.00000)(-5.15,0.00000)(-5.10,0.00000)(-5.05,0.00000)(-5.00,0.00000)(-4.95,0.00000)(-4.90,0.00000)(-4.85,0.00000)(-4.80,0.00000)(-4.75,0.00000)(-4.70,0.00000)(-4.65,0.00000)(-4.60,0.00000)(-4.55,0.00000)(-4.50,0.00000)(-4.45,0.00000)(-4.40,0.00000)(-4.35,0.00000)(-4.30,0.00000)(-4.25,0.00000)(-4.20,0.00000)(-4.15,0.00000)(-4.10,0.00000)(-4.05,0.00000)(-4.00,0.00000)(-3.95,0.00000)(-3.90,0.00000)(-3.85,0.00000)(-3.80,0.00000)(-3.75,0.00000)(-3.70,0.00000)(-3.65,0.00000)(-3.60,0.00000)(-3.55,0.00000)(-3.50,0.00000)(-3.45,0.00000)(-3.40,0.00000)(-3.35,0.00000)(-3.30,0.00000)(-3.25,0.00000)(-3.20,0.00000)(-3.15,0.00000)(-3.10,0.00000)(-3.05,0.00000)(-3.00,0.00000)(-2.95,0.00000)(-2.90,0.00000)(-2.85,0.00000)(-2.80,0.00000)(-2.75,0.00000)(-2.70,0.00000)(-2.65,0.00000)(-2.60,0.00000)(-2.55,0.00000)(-2.50,0.00000)(-2.45,0.00000)(-2.40,0.00000)(-2.35,0.00000)(-2.30,0.00000)(-2.25,0.00000)(-2.20,0.00002)(-2.15,0.00011)(-2.10,0.00041)(-2.05,0.00136)(-2.00,0.00397)(-1.95,0.01008)(-1.90,0.02242)(-1.85,0.04380)(-1.80,0.07568)(-1.75,0.11662)(-1.70,0.16168)(-1.65,0.20444)(-1.60,0.23921)(-1.55,0.26356)(-1.50,0.27824)(-1.45,0.28582)(-1.40,0.28920)(-1.35,0.29048)(-1.30,0.29090)(-1.25,0.29102)(-1.20,0.29105)(-1.15,0.29106)(-1.10,0.29106)(-1.05,0.29106)(-1.00,0.29106)(-0.95,0.29106)(-0.90,0.29106)(-0.85,0.29106)(-0.80,0.29106)(-0.75,0.29106)(-0.70,0.29106)(-0.65,0.29106)(-0.60,0.29106)(-0.55,0.29106)(-0.50,0.29106)(-0.45,0.29106)(-0.40,0.29106)(-0.35,0.29106)(-0.30,0.29106)(-0.25,0.29106)(-0.20,0.29106)(-0.15,0.29106)(-0.10,0.29106)(-0.05,0.29106)(0.00,0.29106)(0.05,0.29106)(0.10,0.29106)(0.15,0.29106)(0.20,0.29106)(0.25,0.29106)(0.30,0.29106)(0.35,0.29106)(0.40,0.29106)(0.45,0.29106)(0.50,0.29106)(0.55,0.29106)(0.60,0.29106)(0.65,0.29106)(0.70,0.29106)(0.75,0.29106)(0.80,0.29106)(0.85,0.29106)(0.90,0.29106)(0.95,0.29106)(1.00,0.29106)(1.05,0.29106)(1.10,0.29106)(1.15,0.29106)(1.20,0.29105)(1.25,0.29102)(1.30,0.29090)(1.35,0.29048)(1.40,0.28920)(1.45,0.28582)(1.50,0.27824)(1.55,0.26356)(1.60,0.23921)(1.65,0.20444)(1.70,0.16168)(1.75,0.11662)(1.80,0.07568)(1.85,0.04380)(1.90,0.02242)(1.95,0.01008)(2.00,0.00397)(2.05,0.00136)(2.10,0.00041)(2.15,0.00011)(2.20,0.00002)(2.25,0.00000)(2.30,0.00000)(2.35,0.00000)(2.40,0.00000)(2.45,0.00000)(2.50,0.00000)(2.55,0.00000)(2.60,0.00000)(2.65,0.00000)(2.70,0.00000)(2.75,0.00000)(2.80,0.00000)(2.85,0.00000)(2.90,0.00000)(2.95,0.00000)(3.00,0.00000)(3.05,0.00000)(3.10,0.00000)(3.15,0.00000)(3.20,0.00000)(3.25,0.00000)(3.30,0.00000)(3.35,0.00000)(3.40,0.00000)(3.45,0.00000)(3.50,0.00000)(3.55,0.00000)(3.60,0.00000)(3.65,0.00000)(3.70,0.00000)(3.75,0.00000)(3.80,0.00000)(3.85,0.00000)(3.90,0.00000)(3.95,0.00000)(4.00,0.00000)(4.05,0.00000)(4.10,0.00000)(4.15,0.00000)(4.20,0.00000)(4.25,0.00000)(4.30,0.00000)(4.35,0.00000)(4.40,0.00000)(4.45,0.00000)(4.50,0.00000)(4.55,0.00000)(4.60,0.00000)(4.65,0.00000)(4.70,0.00000)(4.75,0.00000)(4.80,0.00000)(4.85,0.00000)(4.90,0.00000)(4.95,0.00000)(5.00,0.00000)(5.05,0.00000)(5.10,0.00000)(5.15,0.00000)(5.20,0.00000)(5.25,0.00000)(5.30,0.00000)(5.35,0.00000)(5.40,0.00000)(5.45,0.00000)(5.50,0.00000)(5.55,0.00000)(5.60,0.00000)(5.65,0.00000)(5.70,0.00000)(5.75,0.00000)(5.80,0.00000)(5.85,0.00000)(5.90,0.00000)(5.95,0.00000)(6.00,0.00000)};
\addlegendentry{narrow shell}
\addplot[orange,thick,dashdotted,mark=none] coordinates {(-6.00,0.00095)(-5.95,0.00099)(-5.90,0.00104)(-5.85,0.00109)(-5.80,0.00114)(-5.75,0.00119)(-5.70,0.00125)(-5.65,0.00130)(-5.60,0.00136)(-5.55,0.00142)(-5.50,0.00148)(-5.45,0.00155)(-5.40,0.00162)(-5.35,0.00169)(-5.30,0.00176)(-5.25,0.00183)(-5.20,0.00191)(-5.15,0.00199)(-5.10,0.00207)(-5.05,0.00215)(-5.00,0.00224)(-4.95,0.00233)(-4.90,0.00242)(-4.85,0.00251)(-4.80,0.00261)(-4.75,0.00271)(-4.70,0.00281)(-4.65,0.00291)(-4.60,0.00302)(-4.55,0.00313)(-4.50,0.00324)(-4.45,0.00336)(-4.40,0.00348)(-4.35,0.00360)(-4.30,0.00372)(-4.25,0.00385)(-4.20,0.00397)(-4.15,0.00411)(-4.10,0.00424)(-4.05,0.00438)(-4.00,0.00452)(-3.95,0.00466)(-3.90,0.00481)(-3.85,0.00495)(-3.80,0.00510)(-3.75,0.00526)(-3.70,0.00541)(-3.65,0.00557)(-3.60,0.00573)(-3.55,0.00589)(-3.50,0.00606)(-3.45,0.00622)(-3.40,0.00639)(-3.35,0.00656)(-3.30,0.00674)(-3.25,0.00691)(-3.20,0.00709)(-3.15,0.00727)(-3.10,0.00745)(-3.05,0.00763)(-3.00,0.00781)(-2.95,0.00800)(-2.90,0.00819)(-2.85,0.00838)(-2.80,0.00858)(-2.75,0.00878)(-2.70,0.00898)(-2.65,0.00920)(-2.60,0.00942)(-2.55,0.00966)(-2.50,0.00991)(-2.45,0.01018)(-2.40,0.01048)(-2.35,0.01081)(-2.30,0.01119)(-2.25,0.01163)(-2.20,0.01214)(-2.15,0.01275)(-2.10,0.01347)(-2.05,0.01433)(-2.00,0.01536)(-1.95,0.01661)(-1.90,0.01812)(-1.85,0.01994)(-1.80,0.02213)(-1.75,0.02476)(-1.70,0.02790)(-1.65,0.03163)(-1.60,0.03605)(-1.55,0.04125)(-1.50,0.04732)(-1.45,0.05437)(-1.40,0.06253)(-1.35,0.07186)(-1.30,0.08247)(-1.25,0.09446)(-1.20,0.10794)(-1.15,0.12291)(-1.10,0.13943)(-1.05,0.15758)(-1.00,0.17724)(-0.95,0.19842)(-0.90,0.22103)(-0.85,0.24501)(-0.80,0.27008)(-0.75,0.29610)(-0.70,0.32290)(-0.65,0.35005)(-0.60,0.37730)(-0.55,0.40433)(-0.50,0.43082)(-0.45,0.45627)(-0.40,0.48035)(-0.35,0.50274)(-0.30,0.52296)(-0.25,0.54073)(-0.20,0.55572)(-0.15,0.56771)(-0.10,0.57641)(-0.05,0.58170)(0.00,0.58347)(0.05,0.58170)(0.10,0.57641)(0.15,0.56771)(0.20,0.55572)(0.25,0.54073)(0.30,0.52296)(0.35,0.50274)(0.40,0.48035)(0.45,0.45627)(0.50,0.43082)(0.55,0.40433)(0.60,0.37730)(0.65,0.35005)(0.70,0.32290)(0.75,0.29610)(0.80,0.27008)(0.85,0.24501)(0.90,0.22103)(0.95,0.19842)(1.00,0.17724)(1.05,0.15758)(1.10,0.13943)(1.15,0.12291)(1.20,0.10794)(1.25,0.09446)(1.30,0.08247)(1.35,0.07186)(1.40,0.06253)(1.45,0.05437)(1.50,0.04732)(1.55,0.04125)(1.60,0.03605)(1.65,0.03163)(1.70,0.02790)(1.75,0.02476)(1.80,0.02213)(1.85,0.01994)(1.90,0.01812)(1.95,0.01661)(2.00,0.01536)(2.05,0.01433)(2.10,0.01347)(2.15,0.01275)(2.20,0.01214)(2.25,0.01163)(2.30,0.01119)(2.35,0.01081)(2.40,0.01048)(2.45,0.01018)(2.50,0.00991)(2.55,0.00966)(2.60,0.00942)(2.65,0.00920)(2.70,0.00898)(2.75,0.00878)(2.80,0.00858)(2.85,0.00838)(2.90,0.00819)(2.95,0.00800)(3.00,0.00781)(3.05,0.00763)(3.10,0.00745)(3.15,0.00727)(3.20,0.00709)(3.25,0.00691)(3.30,0.00674)(3.35,0.00656)(3.40,0.00639)(3.45,0.00622)(3.50,0.00606)(3.55,0.00589)(3.60,0.00573)(3.65,0.00557)(3.70,0.00541)(3.75,0.00526)(3.80,0.00510)(3.85,0.00495)(3.90,0.00481)(3.95,0.00466)(4.00,0.00452)(4.05,0.00438)(4.10,0.00424)(4.15,0.00411)(4.20,0.00397)(4.25,0.00385)(4.30,0.00372)(4.35,0.00360)(4.40,0.00348)(4.45,0.00336)(4.50,0.00324)(4.55,0.00313)(4.60,0.00302)(4.65,0.00291)(4.70,0.00281)(4.75,0.00271)(4.80,0.00261)(4.85,0.00251)(4.90,0.00242)(4.95,0.00233)(5.00,0.00224)(5.05,0.00215)(5.10,0.00207)(5.15,0.00199)(5.20,0.00191)(5.25,0.00183)(5.30,0.00176)(5.35,0.00169)(5.40,0.00162)(5.45,0.00155)(5.50,0.00148)(5.55,0.00142)(5.60,0.00136)(5.65,0.00130)(5.70,0.00125)(5.75,0.00119)(5.80,0.00114)(5.85,0.00109)(5.90,0.00104)(5.95,0.00099)(6.00,0.00095)};
\addlegendentry{cold+warm}
\end{axis}
\end{tikzpicture}
\caption{Intrinsic profiles from Eq.~\eqref{eq:profile} for four illustrative
spectra with identical $\qrms$, and hence identical variance. No halo or instrumental
broadening is included.}
\label{fig:profiles}
\end{figure}

For $\beta\ll1$ the half-width of each box is $\Ezero\beta=q\Tnu/2$, independent of
$\ms$. Superposing the boxes with number weight $q^2f_s(q)$ gives, with
$\epsilon\equiv E-\Ezero$,
\begin{equation}
P(\epsilon)=\frac{1}{\Tnu\,{\cal N}}
\int_{2|\epsilon|/\Tnu}^{\infty}q f_s(q)\,dq ,
\label{eq:profile}
\end{equation}
where ${\cal N}=\int_0^\infty q^2f_s(q)\,dq$.
Differentiating for $\epsilon>0$,
\begin{equation}
f_s(q)=-\,\frac{\Tnu^2\,{\cal N}}{2\,q}\,
\frac{dP}{d\epsilon}\bigg|_{\epsilon=q\Tnu/2}.
\label{eq:inversion}
\end{equation}
The intrinsic profile is therefore in one-to-one correspondence with $f_s(q)$. Its
width depends on a single moment, but its shape does not. Explicitly, the odd
central moments vanish at this order and
\begin{equation}
\ave{\epsilon^{2n}}=\left(\frac{\Tnu}{2}\right)^{2n}\frac{\ave{q^{2n}}}{2n+1},
\label{eq:moments}
\end{equation}
so that the excess kurtosis is
\begin{equation}
\kappa_4=\frac{9}{5}\,\frac{\ave{q^4}}{\ave{q^2}^2}-3 .
\label{eq:kurt}
\end{equation}
Figure~\ref{fig:profiles} and Table~\ref{tab:shapes} show four spectra with the same
$\qrms=3.6$. A Maxwellian yields a Gaussian line, a narrow momentum shell yields an
almost flat box, and a cold-plus-warm mixture yields a cusp with extended wings.

\begin{table}[!htbp]
\centering
\caption{Moments of the four illustrative spectra shown in Fig.~\ref{fig:profiles},
each rescaled to the common value $\qrms=3.6$. Functional forms before rescaling:
Fermi--Dirac $f\propto(e^x+1)^{-1}$; Maxwellian $e^{-x^2/2}$; narrow shell
$e^{-(x-2)^2/(2\times0.15^2)}$; cold+warm mixture $0.9\,G_{0.5}+0.1\,G_{2}$ with
$G_a=a^{-3}e^{-x^2/(2a^2)}$. These shapes are chosen solely for illustration and are
not predictions of any specific flavor model. The last two columns give the centroid
shift $\Delta_{A_0=1}$ and the skewness $\gamma_1^{A_0=1}$ for the maximal constant
analyzing power $A_0=1$ (Sec.~\ref{sec:validity}); they are not universal Dirac
predictions.}
\label{tab:shapes}
\small
\begin{tabular}{@{}lcccc@{}}
\toprule
Spectrum & $\ave{q}$ & $\kappa_4$ & $\Delta_{A_0=1}$ [$\mu$eV] & $\gamma_1^{A_0=1}$\\
\midrule
Fermi--Dirac & 3.15 & $+1.26$ & 88 & $+0.32$\\
Maxwellian & 3.32 & $0.00$ & 93 & $-0.03$\\
Narrow shell & 3.59 & $-1.16$ & 100 & $-0.55$\\
Cold+warm & 2.73 & $+9.72$ & 76 & $+1.67$\\
\bottomrule
\end{tabular}
\end{table}

\subsection{Width, shift and skewness}

In terms of the rms comoving momentum
\begin{equation}
\qrms\equiv\ave{q^2}^{1/2}=\left[\frac{\int_0^\infty q^4 f_s(q)\,dq}
{\int_0^\infty q^2 f_s(q)\,dq}\right]^{1/2},
\label{eq:qrms}
\end{equation}
(equal to $3.60$ for a Fermi--Dirac shape), Eq.~\eqref{eq:moments} gives
\begin{equation}
\sigp=\frac{\Tnu\,\qrms}{2\sqrt3}\simeq 48\,\mu\mathrm{eV}\times\qrms
=0.17\meV\left(\frac{\qrms}{3.6}\right).
\label{eq:sigp}
\end{equation}
This is independent of $\ms$, because $\Ezero\propto\ms$ while $\beta\propto1/\ms$.
At second order the centers of the individual boxes are shifted by
$\gamma\Ezero-\Ezero\simeq(\beta^2/2)\Ezero$. Averaging with the number weight
$q^2f_s(q)$ yields the mean shift
\begin{equation}
\Delta E=\frac{(\Tnu\qrms)^2}{4\ms}\simeq1.3\times10^{-11}\eV
\left(\frac{\qrms}{3.6}\right)^{2}\!\left(\frac{7.1\keV}{\ms}\right).
\label{eq:dE}
\end{equation}
(The same order of magnitude is obtained if the spectrum is instead weighted by the
observer-frame decay rate $\propto1/\gamma$; the difference appears only at
${\cal O}(\beta^4)$ and remains negligible.) The box centers also generate a
skewness of order $\beta_{\rm rms}\sim10^{-7}$, far below any foreseeable
sensitivity. Both the ${\cal O}(\beta^2)$ shift and the skewness are therefore
irrelevant for observations; the leading observable property of the intrinsic
profile remains the variance $\sigp^2$ controlled by $\qrms$.

\subsection{Numerical check}

We sampled $4\times10^6$ decays for each spectrum of Table~\ref{tab:shapes}, with
first-order kinematics. The sample widths agree with Eq.~\eqref{eq:sigp}
($1.742\times10^{-4}$\,eV, using $\Tnu=1.676\times10^{-4}$\,eV) to better than
$0.1\%$, and the sample values of $\kappa_4$ agree with Eq.~\eqref{eq:kurt} within
Monte-Carlo noise. The second-order shift of Eq.~\eqref{eq:dE} and the associated
skewness lie far below the Monte-Carlo noise and are confirmed only by the analytic
expansion.

% ==============================================================================
\section{Conditions of validity: spin and clustering}
\label{sec:validity}
% ==============================================================================

\subsection{Spin, helicity, and the angular analyzing power}

For a polarized spin-$1/2$ parent, the most general distribution linear in
the spin projection has the form
\begin{equation}
\frac{1}{\Gamma}\frac{d\Gamma}{d\cos\theta^*}
=\frac12\left[1+\mathcal A\,P\cos\theta^*\right],
\qquad |\mathcal A P|\leq1,
\label{eq:angular}
\end{equation}
where $P$ is the degree of polarization along the chosen spin axis and
$\mathcal A$ is the angular analyzing power. For the two-body decay of a
Majorana neutrino into a lighter Majorana neutrino and a self-conjugate boson,
CPT invariance implies an isotropic daughter distribution at leading order,
independently of the polarization of the parent~\cite{Balantekin2019}. Thus,
for the radiative channel considered here, the leading-order Majorana case has
$\mathcal A=0$. For Dirac neutrinos the distribution is generally anisotropic, with an analyzing power
fixed by the magnetic and electric transition dipole moments~\cite{Balantekin2019}. If
the decay is induced by active--sterile mixing and the daughter is effectively
massless~\cite{PalWolfenstein1982}, the two moments have equal magnitude, so that
$|{\cal A}|=1$, with ${\cal A}=-1$ for $\nu_s$ and $+1$ for $\bar\nu_s$. More general
transition couplings give $|{\cal A}|\le1$.

The parents are produced with $k\gg\ms$ through mixing with chiral active states, hence
with helicity $h\simeq-1$ ($\nu_s$) or $+1$ ($\bar\nu_s$), and free streaming in a
homogeneous universe preserves it. Along the momentum axis the product ${\cal A}h$ is
then $+1$ for both, in the minimal Dirac case.

For a population whose spin is correlated with its momentum, the quantity entering the spectrum is $A(q)=\mathcal A(q)P(q)$. To first order in $\beta=qT_{\nu,0}/m_s$,
the conditional photon-energy distribution is
\begin{equation}
P(\epsilon\mid q)=\frac{1}{qT_{\nu,0}}
\left[1+\frac{2A(q)\epsilon}{qT_{\nu,0}}\right],
\quad |\epsilon|\leq\frac{qT_{\nu,0}}{2},
\label{eq:angularbox}
\end{equation}
where $\epsilon=E-E_0$. Averaging with the parent number weight
$q^2f_s(q)$ gives
\begin{align}
P_A(\epsilon)=&\frac{1}{T_{\nu,0}\mathcal N}
\int_{2|\epsilon|/T_{\nu,0}}^\infty q f_s(q)\,dq \nonumber\\
&+\frac{2\epsilon}{T_{\nu,0}^2\mathcal N}
\int_{2|\epsilon|/T_{\nu,0}}^\infty A(q)f_s(q)\,dq .
\label{eq:profileA}
\end{align}
The first term is the isotropic profile of Eq.~\eqref{eq:profile} and is even in
$\epsilon$; the second is odd. The two are therefore separable,
$P_\pm(\epsilon)=[P_A(\epsilon)\pm P_A(-\epsilon)]/2$. The even part obeys
Eq.~\eqref{eq:inversion} and yields $f_s(q)$ for \emph{any} $A(q)$. For $\epsilon>0$ the
odd part then gives
\begin{equation}
A(q)f_s(q)=-\,\frac{\Tnu^3{\cal N}}{4}\,
\frac{d}{d\epsilon}\!\left[\frac{P_-(\epsilon)}{\epsilon}\right]_{\epsilon=q\Tnu/2}.
\label{eq:oddinv}
\end{equation}
Thus an ideal intrinsic line would determine both $f_s(q)$ and $A(q)$; no prior
knowledge of the angular kernel is needed. With
$\langle X\rangle_N={\cal N}^{-1}\int q^2f_s X\,dq$,
\begin{align}
\langle\epsilon\rangle&=\frac{\Tnu}{6}\langle A(q)q\rangle_N,
\label{eq:centroidA}\\
\mathrm{Var}(\epsilon)&=\frac{\Tnu^2}{12}\langle q^2\rangle_N
-\frac{\Tnu^2}{36}\langle A(q)q\rangle_N^2 .
\label{eq:varianceA}
\end{align}
For constant $A(q)=A_0$ the centroid shift is $\Delta_A=A_0\Tnu\langle q\rangle_N/6$,
which for $A_0=1$ and a Fermi--Dirac shape is $\simeq9\times10^{-5}$\,eV. Since $\ms$ is
itself inferred from the line position, a constant shift of this kind cannot be
separated from a change of $\ms$. The entries for $A_0=1$ in Table~\ref{tab:shapes}
correspond to the minimal Dirac case with unclustered parents; they are not predictions
for other transition couplings or polarizations.

\subsection{Clustered dark matter and the phase-space bound}

The intrinsic profile derived in Sec.~\ref{sec:kin} (Eqs.~\eqref{eq:profile}--\eqref{eq:inversion})
applies strictly to parents that have only redshifted since production---an
unclustered or free-streaming component. In a virialized halo the situation is
different: the velocity distribution is set by gravitational collapse and the
halo potential. The primordial momentum distribution is \emph{not} an independent
Gaussian component that can simply be added in quadrature to the orbital velocity
(see also the explicit caveat in Sec.~\ref{sec:budget}). Liouville's theorem states
that fine-grained phase-space density is conserved along collisionless trajectories,
while coarse-grained phase-space density cannot exceed the primordial
maximum~\cite{Tremaine1979,Boyarsky2009,Shao2013}. It does not, without additional
assumptions, imply a universal bound
$\sigma_v\gtrsim v_{\rm rms,prim}(\rho/\bar\rho)^{1/3}$.

For clarity, a conditional Tremaine--Gunn-type bound can be derived by assuming
an isotropic Maxwellian coarse-grained halo distribution with one-dimensional
velocity dispersion $\sigma_v$ and maximum occupation $f_{\max}$ per internal
state. With $g$ populated internal states and natural units,
\begin{align}
\rho&=g m_s\int\frac{d^3p}{(2\pi)^3}f_{\rm cg}(p),\\
f_{\rm cg}(p)&=f_{\rm cg}(0)\exp\!\left[-\frac{p^2}{2m_s^2\sigma_v^2}\right].
\end{align}
The Gaussian integral gives
$f_{\rm cg}(0)=(2\pi)^{3/2}\rho/(g m_s^4\sigma_v^3)$. Since
$f_{\rm cg}(0)\leq f_{\max}$, it follows that
\begin{equation}
\sigma_v\geq
\left[\frac{(2\pi)^{3/2}\rho}{g m_s^4 f_{\max}}\right]^{1/3}.
\label{eq:TG}
\end{equation}
This bound depends on the maximum fine-grained occupation, not on $\qrms$ alone. As an
example, take a Fermi--Dirac-shaped distribution whose normalization is fixed by the
dark-matter abundance. The normalization then cancels in the product $g f_{\max}$, and
for an overdensity $\Delta=\rho/\bar\rho_{\rm DM}$ one finds
\begin{equation}
\sigma_v\gtrsim\frac{\Tnu}{\ms}\,(2.9\,\Delta)^{1/3}.
\end{equation}
For $\ms=7.1$\,keV and $\Delta=10^6$ (the local Galactic value is
$\sim3\times10^5$~\cite{deSalas2021,Planck2018}) this is about $1\,\mathrm{km\,s^{-1}}$,
or $12$\,meV in photon energy: well below the dwarf-galaxy dispersion. The number is
specific to this spectral shape and is a lower limit, not an additional broadening term.
Orbital motion in a halo changes the momentum direction, so a primordial spin--momentum
correlation need not survive for bound parents; its evolution is a dynamical question
not addressed here.

% ==============================================================================
\section{Width budget in a realistic observation}
\label{sec:budget}
% ==============================================================================

An observed line is broadened by several independent mechanisms,
\begin{equation}
\sigtot^2=\sigh^2+\sigp^2+\sigi^2,
\label{eq:sigtot}
\end{equation}
where $\sigi$ is independent of the source. As emphasized in
Sec.~\ref{sec:validity}, adding $\sigp$ in quadrature to the halo width is
\emph{not} a dynamical decomposition for clustered dark matter; the primordial
distribution enters through phase-space constraints rather than as an extra
Doppler term. We nevertheless use Eq.~\eqref{eq:sigtot} as an idealized benchmark
that quantifies how large a primordial imprint would have to be in order to be
visible against realistic halo and instrumental widths. Real halo and detector
profiles are not exactly Gaussian and must be convolved in a data analysis.

\paragraph{Halo broadening.} The DM particles are bound in a gravitational potential,
and their line-of-sight velocity dispersion $\sigma_v$ gives
$\sigh=\Ezero\,\sigma_v/c$. This is independent of the production mechanism. For
$\Ezero=3.55$\,keV, typical order-of-magnitude values are $\sigma_v\sim10\,\mathrm{km\,s^{-1}}$
for dwarf spheroidals~\cite{Walker2009}, $\sim100$--$150\,\mathrm{km\,s^{-1}}$ for the
Milky Way halo and $\sim10^{3}\,\mathrm{km\,s^{-1}}$ for massive galaxy clusters~\cite{Evrard2008}, corresponding to
$\sigh\simeq0.12$, $1.4$ and $12$\,eV, respectively. For the Milky Way we take $120\,\mathrm{km\,s^{-1}}$ as a representative benchmark; the local value of the refined standard halo model is larger, about $165\,\mathrm{km\,s^{-1}}$~\cite{Evans2019}, which only strengthens the conclusions.

\paragraph{Instrumental broadening.} The XRISM/Resolve microcalorimeter has an energy
resolution of $\simeq4.5$--$5$\,eV FWHM~\cite{Ishisaki2018,Ishisaki2025,Porter2025}, i.e.\
$\sigi\simeq2.0$\,eV, and, after the mission reformulation, the NewAthena X-IFU requirement is $4$\,eV
FWHM~\cite{Peille2025}, i.e.\ $\sigi\simeq1.7$\,eV.

\paragraph{Gravitational shift.} The gravitational redshift follows from the depth of
the potential, $|\Phi|/c^2\sim v_{\rm dyn}^2/c^2$. It is of order $10^{-9}$ for
dwarfs~\cite{Walker2009}, $10^{-6}$ for the Milky Way (as inferred from the local
escape speed~\cite{Monari2018}) and $10^{-5}$ for clusters~\cite{Wojtak2011},
shifting the line by
$\sim\Ezero|\Phi|/c^2\sim4\,\mu$eV to $40\meV$. Even the smallest value exceeds the
primordial shift of Eq.~\eqref{eq:dE} by several orders of magnitude.

\begin{table}[!htbp]
\centering
\caption{Contributions to the observed line at $\Ezero=3.55$\,keV ($\ms=7.1$\,keV).
Halo values are order-of-magnitude estimates; the primordial rows use
Eqs.~\eqref{eq:sigp}--\eqref{eq:dE}. The Lyman-$\alpha$-bounded row uses
$\mwdm\gtrsim5.7$\,keV (Sec.~\ref{sec:where}).}
\label{tab:budget}
\small
\begin{tabular}{@{}lc@{}}
\toprule
Contribution & Size [eV]\\
\midrule
Primordial width ($\qrms=0.5$--$10$) & $(2.4$--$48)\times10^{-5}$\\
Primordial width (Ly-$\alpha$) & $\lesssim2.7\times10^{-5}$\\
Primordial shift $\Delta E$ & $\sim10^{-11}$\\
Gravitational shift (dwarf--cluster) & $4\times10^{-6}$--$4\times10^{-2}$\\
Halo width (dwarf/MW/cluster) & $0.12$/$1.4$/$12$\\
Resolve $\sigi$ (4.7\,eV FWHM) & $2.0$\\
X-IFU $\sigi$ (4\,eV FWHM) & $1.7$\\
\bottomrule
\end{tabular}
\end{table}

Table~\ref{tab:budget} summarizes the budget. Even for $\qrms=10$, $\sigp=0.48$\,meV
is about $250$ times smaller than the dwarf-galaxy width and about $4\times10^{3}$
times smaller than the instrumental $\sigma$. A line-width difference of
${\cal O}(1)$\,eV cannot originate from the direct Doppler effect of the primordial
spectrum.

% ==============================================================================
\section{Detectability of a primordial width difference}
\label{sec:detect}
% ==============================================================================

Even though the primordial width is far below the resolution, a large photon sample
might in principle reveal a tiny change of $\sigtot$. To bound this we use the Fisher
estimate of the width of a Gaussian line detected with $\Nsig$ photons in a
background-free (i.e.\ optimistic) setting,
\begin{equation}
\delta\sigtot=\frac{\sigtot}{\sqrt{2\Nsig}}.
\label{eq:fisher}
\end{equation}
For a Gaussian line the statistical error on the fitted width is $\sigtot/\sqrt{2\Nsig}$~\cite{Cramer1946,LenzAyres1992}.
Two spectra $A$, $B$ with primordial widths $\sigp^{A}$, $\sigp^{B}$ change the total
width by $\Delta\sigtot\simeq|(\sigp^{B})^2-(\sigp^{A})^2|/(2\sigtot)$. Requiring
$\Delta\sigtot\ge n\,\delta\sigtot$ for an $n\sigma$ separation gives
\begin{equation}
\Nsig\;\ge\;\frac{2\,n^2\,\sigtot^4}{\big[(\sigp^{B})^2-(\sigp^{A})^2\big]^2}
=\frac{2\,n^2\,\sigtot^4}{(r^2-1)^2\,(\sigp^{A})^4},
\label{eq:Nreq}
\end{equation}
where $r\equiv\qrms^{B}/\qrms^{A}$. The steep dependence on $\sigtot^4$ and
$(\sigp)^{-4}$ is the quantitative content of the statement that the primordial
width is buried under the other contributions. The benchmark values $\qrms^A=3.6$ and
$r=1.5$--$2$ are chosen for illustration; they exceed the indicative bound of
Eq.~\eqref{eq:lya} at $\ms=7.1$\,keV, and colder spectra require still more photons
(roughly $\Nsig\propto(\qrms^A)^{-4}$).

\begin{table}[!htbp]
\centering
\caption{Signal photons required for a $3\sigma$ separation of two spectra
(Eq.~\ref{eq:Nreq}), with $\qrms^{A}=3.6$ and $r=\qrms^B/\qrms^A$. The expected number
of photons is $\sim3\times10^{3}$ for a flux of $10^{-6}\,\mathrm{cm^{-2}\,s^{-1}}$,
an effective area of $300\,\mathrm{cm^2}$ and $10$\,Ms (illustrative).}
\label{tab:Nreq}
\small
\begin{tabular}{@{}lccc@{}}
\toprule
Configuration & $\sigtot$ [eV] & $r=1.5$ & $r=2$\\
\midrule
Resolve + dwarf & 2.0 & $2.0\times10^{17}$ & $3.5\times10^{16}$\\
Resolve + Milky Way & 2.5 & $4.5\times10^{17}$ & $7.9\times10^{16}$\\
X-IFU + dwarf & 1.7 & $1.1\times10^{17}$ & $1.8\times10^{16}$\\
\bottomrule
\end{tabular}
\end{table}

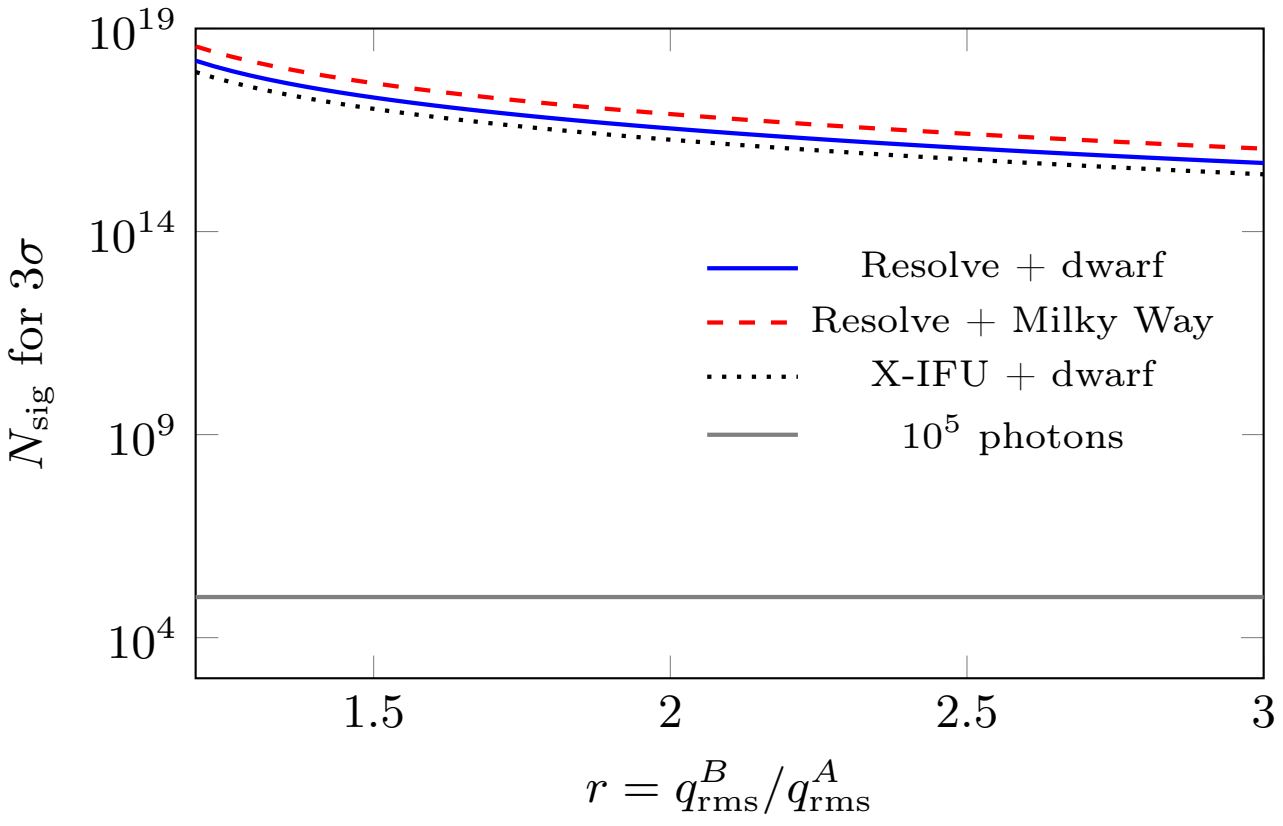
\begin{figure}[!htbp]
\centering
\begin{tikzpicture}
\begin{semilogyaxis}[width=\columnwidth,height=0.68\columnwidth,
xlabel={$r=\qrms^B/\qrms^A$},ylabel={$\Nsig$ for $3\sigma$},xmin=1.2,xmax=3,
ymin=1e3,ymax=1e19,domain=1.2:3,samples=60,
legend style={font=\scriptsize,draw=none,at={(0.98,0.5)},anchor=east}]
\addplot[blue,thick] {18*1.999^4/((x^2-1)^2*(1.742e-4)^4)};
\addlegendentry{Resolve + dwarf}
\addplot[red,thick,dashed] {18*2.450^4/((x^2-1)^2*(1.742e-4)^4)};
\addlegendentry{Resolve + Milky Way}
\addplot[black,thick,dotted] {18*1.703^4/((x^2-1)^2*(1.742e-4)^4)};
\addlegendentry{X-IFU + dwarf}
\addplot[gray,thick] {1e5};
\addlegendentry{$10^5$ photons}
\end{semilogyaxis}
\end{tikzpicture}
\caption{Signal photons required for a $3\sigma$ width separation,
Eq.~\eqref{eq:Nreq}, with $\qrms^A=3.6$.}
\label{fig:counts}
\end{figure}

Table~\ref{tab:Nreq} and Fig.~\ref{fig:counts} show that more than $10^{16}$ photons
are needed for $r=2$, at least eleven orders of magnitude above the expected
$10^3$--$10^5$. Equation~\eqref{eq:Nreq} also presupposes that
$\sigh^2+\sigi^2$ is known to about $10^{-7}\,\mathrm{eV}^2$. A $10\%$ uncertainty on
the Milky-Way dispersion alone shifts $\sigtot$ by $\sim0.08$\,eV, millions of times
the effect sought. These photon counts are therefore optimistic lower bounds: any
realistic background, imperfect knowledge of the instrumental line-spread function,
or residual uncertainty in the halo velocity profile increases the required exposure
still further.

\paragraph{Shape at fixed width.} If two spectra have equal $\qrms$, the first
difference is in the fourth moment. A Gaussian external broadening dilutes the excess
kurtosis to $\kappa_4(\sigp/\sigtot)^4$, while its statistical error~\cite{Cramer1946} for a Gaussian
line is $\sqrt{24/\Nsig}$. An $n\sigma$ separation therefore requires
\begin{equation}
\Nsig\ge\frac{24\,n^2}{(\Delta\kappa_4)^2}\left(\frac{\sigtot}{\sigp}\right)^{8}.
\end{equation}
For Fermi--Dirac against Maxwellian ($\Delta\kappa_4=1.26$) and $n=3$ this gives
$10^{34}$--$10^{35}$ for the configurations of Table~\ref{tab:Nreq}. These estimates
assume a perfectly known line-spread function and no background; a joint likelihood
with nuisance parameters would only degrade the sensitivity. In short, neither the
width nor the shape of the observed line can realistically encode the primordial
momentum distribution.

% ==============================================================================
\section{Where the flavor information actually lives}
\label{sec:where}
% ==============================================================================

The result of Secs.~\ref{sec:kin}--\ref{sec:detect} does not mean that the line carries
no information; it means that the spectral shape information is inaccessible with
foreseeable observations. The line energy and flux remain powerful observables, and
two further handles are useful in combination.

\paragraph{(i) The line position and flux fix $(\ms,\sinsq)$.}
The line energy gives $\ms=2E_{\rm line}(1+z)$ to a precision limited only by the
energy calibration. The decay rate is~\cite{PalWolfenstein1982,Barger1995}
\begin{equation}
\Gamma=1.38\times10^{-29}\,\mathrm{s}^{-1}\left(\frac{\sinsq}{10^{-7}}\right)\!\left(\frac{\ms}{1\keV}\right)^{5},
\label{eq:Gamma}
\end{equation}
and the line flux per solid angle is
$d\Phi/d\Omega=(\Gamma/4\pi\ms)\int\rho_{\rm DM}\,dl$~\cite{Boyarsky2019}. If $\nu_s$ constitutes all of the dark matter (and the standard Majorana normalization is used in
Eq.~\eqref{eq:Gamma}), a line detection
yields the point $(\ms,\sinsq)$, with the DM column density as the dominant uncertainty.
The flavor pattern and asymmetry magnitude change the region of this plane in which the
observed abundance $\Omega_{\rm DM}h^2\simeq0.12$~\cite{Planck2018} is reproduced.

\paragraph{(ii) Spectral warmness constrains $\qrms$.}
Free streaming suppresses small-scale structure~\cite{BodeOstrikerTurok2001,Viel2005}. Approximately matching the rms
velocity $\Tnu\qrms/\ms$ to that of a thermal relic of mass $\mwdm$ and equal
abundance (Appendix~\ref{app:wdm}) gives
\begin{equation}
\left(\frac{\mwdm}{\keV}\right)^{4/3}
=0.807\left(\frac{\Omega_{\rm DM}h^2}{0.12}\right)^{1/3}
\frac{\ms/\keV}{\qrms},
\label{eq:wdm}
\end{equation}
with all masses in keV. Lyman-$\alpha$ limits depend on the assumed thermal history
of the intergalactic medium, e.g.\ $\mwdm>3.1$\,keV~\cite{Villasenor2023} and
$\mwdm>5.7$\,keV~\cite{Irsic2024} (both at 95\% CL). The latter gives the indicative
bound
\begin{equation}
\qrms\lesssim0.079\,\frac{\ms}{1\keV},\qquad
\sigp\lesssim3.8\,\mu\mathrm{eV}\times\frac{\ms}{1\keV},
\label{eq:lya}
\end{equation}
while the former gives $\qrms\lesssim0.18\,\ms/\keV$. Equal $\qrms$ does not imply
equal transfer functions $T(k)=[P(k)/P_{\rm CDM}(k)]^{1/2}$, so these numbers are
estimates for non-thermal spectra~\cite{Murgia2018,Ballesteros2021}. A quantitative
exclusion requires $T(k)$ computed with a Boltzmann code from the actual $f_s(q)$ of
each flavor pattern~\cite{Lesgourgues2011}. Milky-Way satellite counts give a comparable or stronger bound on thermal relics, $\mwdm>6.5$\,keV at 95\% CL~\cite{Nadler2021}, under their own modelling assumptions.

\paragraph{(iii) A consistency test.}
Since $\mwdm\propto\qrms^{-3/4}$, a flavor pattern that produces a spectrum
warmer by a factor $r$ in $\qrms$ lowers the equivalent $\mwdm$ by $r^{3/4}$ at fixed
$\ms$. For $r=2$ this is a factor $1.7$. A given flavor model $\mathcal{M}$
makes a definite prediction $\qrms^{\mathcal{M}}(\ms,\sinsq)$ along the abundance curve; a
detected line then fixes a point of that curve, and the predicted $\mwdm$ can be
confronted with Lyman-$\alpha$, strong-lensing or satellite-count constraints~\cite{Enzi2021,Nadler2021}. Because
Ref.~\cite{Akita2026} finds that larger asymmetries give warmer spectra, models with
large flavor asymmetries predict, at a given $(\ms,\sinsq)$, a smaller $\mwdm$ than
models with small asymmetries. This cross-check between an X-ray measurement and a
structure-formation measurement is the natural place to look for flavor information.
Quantifying it requires the full $f_s(q)$ of each pattern from a kinetic solver, which
is beyond the scope of this kinematic study.

% ==============================================================================
\section{Discussion and conclusions}
\label{sec:concl}
% ==============================================================================

For unclustered parents the intrinsic decay line determines the momentum spectrum
completely: the even part of the profile gives $f_s(q)$,
Eqs.~\eqref{eq:profile}--\eqref{eq:inversion}, and an odd part, if present, gives the
angular analyzing power, Eq.~\eqref{eq:oddinv}. The information resides, however, at the
sub-meV level, far below halo and instrumental broadening, and is inaccessible with any
realistic photon sample. The quantitative estimates of Sec.~\ref{sec:detect} are
optimistic lower bounds; inclusion of background, line-spread-function uncertainty,
and halo-profile systematics only strengthens this conclusion.

The kinematic results are model-independent: they apply to any production spectrum
$f_s(q)$. The illustrative shapes used in Fig.~\ref{fig:profiles} and
Table~\ref{tab:shapes} serve solely to demonstrate that even large differences in
higher moments remain undetectable once external broadening is present. Concrete
flavor patterns must be taken from kinetic calculations such as those of
Refs.~\cite{Akita2026,Gorbunov2026}.

Scope and limitations. (a) For the specific Majorana radiative two-body decay
considered here, leading-order isotropy follows from the result of
Ref.~\cite{Balantekin2019}; the general angular-kernel formalism also covers Dirac
or more general transition scenarios. (b) The intrinsic profile of
Sec.~\ref{sec:kin} applies to unclustered parents; in bound halos the primordial
distribution acts through phase-space constraints and structure formation, not as
an additive Doppler term (Sec.~\ref{sec:validity}). (c) Halo widths quoted in
Sec.~\ref{sec:budget} are order-of-magnitude values. (d) The mapping to $\mwdm$ is
a velocity-moment proxy and should be replaced by transfer functions computed from
the actual non-thermal distribution for precision work.

The practical route to flavor information is therefore clear. A natural continuation
is to compute $f_s(q)$ for representative $(L_e,L_\mu,L_\tau)$ patterns, obtain their
structure-formation transfer functions with a Boltzmann code, and perform a joint
analysis of X-ray line searches, Lyman-$\alpha$ forest data, strong-lensing
constraints, and satellite counts~\cite{Enzi2021,Nadler2021}. Until such spectra are
available, the line profile itself cannot be used to discriminate among flavor
asymmetry scenarios.

\begin{acknowledgments}
The author thanks Dr.\ Z.\ Rezaei for valuable discussions and comments.
All numerical results and figures are reproduced by the accompanying script
\texttt{linebudget.py} (Python~3, NumPy) and the \LaTeX{} source.
\end{acknowledgments}

% ==============================================================================
\appendix
\section{\texorpdfstring{Relation between $\qrms$ and the thermal-relic mass}{Relation between q rms and the thermal-relic mass}}
\label{app:wdm}
% ==============================================================================

For a thermal relic of mass $\mwdm$ and temperature $T_x$, the distribution is
$f\propto(e^{k/T_x}+1)^{-1}$ and its rms comoving momentum is
\begin{equation}
\qrms^{\rm th}=\left[\frac{\int_0^\infty x^4/(e^x+1)\,dx}{\int_0^\infty x^2/(e^x+1)\,dx}\right]^{1/2}\frac{T_x}{T_\nu}=3.60\,\frac{T_x}{T_\nu}.
\end{equation}
Since $\Omega h^2=(\mwdm/94\eV)(T_x/T_\nu)^3$~\cite{LesgourguesPastor2006} is the relic abundance, it follows that $T_x/T_\nu=(94\eV\,\Omega h^2/\mwdm)^{1/3}$. Equating the
present-day rms velocities, $\Tnu\qrms^{\rm th}/\mwdm=\Tnu\qrms/\ms$, gives
\begin{align}
\left(\frac{\mwdm}{\keV}\right)^{4/3}
&=3.60\,(0.094\,\Omega h^2)^{1/3}
\frac{\ms/\keV}{\qrms}\nonumber\\
&=0.807\left(\frac{\Omega h^2}{0.12}\right)^{1/3}
\frac{\ms/\keV}{\qrms},
\end{align}
which is Eq.~\eqref{eq:wdm}. This matching is a velocity-moment proxy, not an equality of linear transfer functions for arbitrary non-thermal spectra. Setting $\qrms=3.60$ recovers
$\ms/\keV=4.46(\mwdm/\keV)^{4/3}$, close to the standard
Dodelson--Widrow relation~\cite{Viel2005,BodeOstrikerTurok2001}. Since these spectra
share the Fermi--Dirac shape, this checks the normalization but not the accuracy of
the mapping for other shapes.

% ==============================================================================
% Bibliography (embedded)
% ==============================================================================

\end{document}